\documentclass[10pt,a4paper]{article}
\usepackage[a4paper,left=25mm,right=25mm,top=25mm,bottom=24mm,headheight=14pt,headsep=24pt,footskip=28pt]{geometry}
\usepackage[T1]{fontenc}
\usepackage[utf8]{inputenc}
\usepackage{amsmath,amssymb,amsthm}
\usepackage{mathpazo}
\usepackage{microtype}
\usepackage{xcolor}
\definecolor{reportblue}{rgb}{0,0,0.50}
\usepackage[colorlinks=true,linkcolor=reportblue,citecolor=reportblue,urlcolor=reportblue]{hyperref}
\hypersetup{pdftitle={Deterministic Combinatorial k-Dyck Edit Distance in O(n) + soft-O(k cubed) Time},pdfauthor={Filippo di Gravina},pdfkeywords={Dyck edit distance, parameterized algorithms, deterministic algorithms}}
\newtheoremstyle{compactplain}{11.5pt}{11.5pt}{\normalfont}{}{\bfseries}{.}{.5em}{}
\theoremstyle{compactplain}
\newtheorem{theorem}{Theorem}[section]
\newtheorem{lemma}[theorem]{Lemma}
\newtheorem{corollary}[theorem]{Corollary}
\newcommand{\ed}{\operatorname{ed}_{\mathrm D}}
\newcommand{\Ot}{\widetilde O}
\newcommand{\floor}[1]{\left\lfloor #1\right\rfloor}

\newcommand{\ind}{\mathbf{1}}
\usepackage{titlesec,enumitem,fancyhdr,needspace}
\makeatletter
\renewenvironment{proof}[1][\proofname]{\par\Needspace{5\baselineskip}
  \pushQED{\qed}%
  \normalfont\topsep11.5\p@\relax
  \trivlist
  \item[\hskip\labelsep\normalfont\bfseries #1\@addpunct{.}]\ignorespaces
}{\popQED\endtrivlist\@endpefalse}
\newenvironment{attachedproof}{%
  \par\removelastskip\unpenalty\nobreak
  \pushQED{\qed}\normalfont
  \setlength{\parskip}{0pt}\noindent\textbf{Proof.}\enspace
  \setlength{\parskip}{11.5pt}\ignorespaces
}{\popQED\par}
\makeatother
\titleformat{\section}{\large\bfseries}{\thesection}{1em}{}
\titleformat{\subsection}{\normalsize\bfseries}{\thesubsection}{1em}{}
\titlespacing*{\section}{0pt}{6pt}{3pt}
\titlespacing*{\subsection}{0pt}{3pt}{2pt}
\titlespacing*{\paragraph}{0pt}{0pt}{0.8em}
\setlist{itemsep=0pt,topsep=2pt,parsep=0pt,partopsep=0pt,leftmargin=1.6em}
\begin{document}
\raggedbottom
\makeatletter
\renewcommand{\normalsize}{\@setfontsize\normalsize{10pt}{11.5pt}%
\abovedisplayskip 3.5pt\belowdisplayskip 3.5pt%
\abovedisplayshortskip 3.5pt\belowdisplayshortskip 3.5pt%
\lineskiplimit -3pt\lineskip 0pt\let\@listi\@listI}
\makeatother
\normalsize
\setlength{\parindent}{0pt}
\setlength{\parskip}{11.5pt}
\rightskip=0pt plus 1fil
\makeatletter
\@rightskip=\rightskip
\makeatother
\everydisplay\expandafter{\the\everydisplay\lineskiplimit=0pt\lineskip=1pt}
\spaceskip=.95\fontdimen2
\xspaceskip=\spaceskip
\frenchspacing
\mathsurround=0pt
\thinmuskip=1.5mu
\medmuskip=1.5mu
\thickmuskip=2mu
\setlength{\jot}{1.5pt}
\clubpenalty=10000\widowpenalty=10000
{\setlength{\parskip}{0pt}\centering
{\fontsize{14}{16}\selectfont\bfseries Deterministic Combinatorial $k$-Dyck Edit Distance in
$O(n)+\widetilde O(k^3)$ Time\par}
\vspace{6pt}
{\normalsize\bfseries Filippo di Gravina\par}
\vspace{3pt}
{\normalsize Universit\`a degli Studi di Bari Aldo Moro\par}
{\normalsize\href{mailto:f.digravina2@studenti.uniba.it}{\texttt{f.digravina2@studenti.uniba.it}}\par}
}
\vspace{5pt}
{\setlength{\parskip}{0pt}\centering\large\bfseries Abstract\par}
\vspace{2pt}
\begin{list}{}{\setlength{\leftmargin}{12.5mm}\setlength{\rightmargin}{12.5mm}\setlength{\topsep}{0pt}\setlength{\parsep}{0pt}\setlength{\partopsep}{0pt}\setlength{\parskip}{0pt}}
\item\relax
\begingroup
\raggedright
\spaceskip=.95\fontdimen2
\xspaceskip=\spaceskip
\mathsurround=0pt
\thinmuskip=1.5mu
\medmuskip=1.5mu
\thickmuskip=2mu
We give a deterministic combinatorial algorithm for $k$-Dyck edit distance in \mbox{$O(n+k^3\log^2(2+k))$} time and \mbox{$O(n+k^3)$} space, returning the exact distance if at most $k$ and $k+1$ otherwise. We improve the parameter exponent from $4.5$ to $3$, ignoring subpolynomial factors, and from $5$ to $3$ among combinatorial algorithms. We retain the cluster--trapezoid decomposition of Fried et al. but replace its dense cluster dynamic program with height-normalized profiles that are monotone on each parity class. Threshold frontiers are constructed by height-restricted searches and dynamic weighted interval minima. Under the combinatorial clique conjecture, the cubic parameter exponent is optimal among combinatorial algorithms.
\par\endgroup
\end{list}

\section{Introduction}
The Dyck language over a paired alphabet consists of all properly nested sequences of opening and closing parentheses. In the $k$-Dyck edit distance problem, the input is a string $S$ of length $n$ over such an alphabet and an integer $k\geq 0$. The objective is to compute $\min\{\ed(S),k+1\}$, where $\ed$ is the minimum number of unit-cost insertions, deletions and substitutions needed to obtain a Dyck string.

\begin{theorem}\label{thm:main}
Given a string of $n$ parentheses and a threshold $k$, the $k$-Dyck edit distance problem can be solved in deterministic worst-case time
\[
O\bigl(n+k^3\log^2(2+k)\bigr)
\]
and $O(n+k^3)$ space. The algorithm is combinatorial.
\end{theorem}

\paragraph{Previous work.}
Backurs and Onak~\cite{BO} gave an $O(n+k^{16})$-time algorithm. Fried et al.~\cite{F} improved this to $O(n+k^5)$ combinatorially and $O(n+k^{4.853059})$ deterministically using fast matrix multiplication. The revised randomized exponent is $4.544184$~\cite{F,Durr}. The exponent $5/2+\omega(1,1/2,1)$ in~\cite{Durr} gives $O(n+k^{4.5+o(1)})$ using $\omega(1,1/2,1)=2$ from the preprint of Uzna\'nski~\cite{Uznanski}; the derandomization of rectangular monotone min-plus multiplication by Jin et al.~\cite{Jin} makes this bound deterministic. Here $\omega(1,\beta,1)$ denotes the exponent for multiplying an $s\times s^\beta$ matrix by an $s^\beta\times s$ matrix.

Theorem~\ref{thm:main} reduces the parameter exponent from $4.5$ to $3$ up to $o(1)$ terms, and the combinatorial exponent from $5$ to $3$. For the weighted variant, Das et al.~\cite{Das} give an $O(n+k^{12})$ bound under a skewmetric assumption.

\paragraph{Overview.}
The decomposition of Fried et al. has $O(k)$ pivots and $O(k^2)$ endpoints. We avoid its potentially $\Theta(k^4)$ cluster entries by adding height differences to twice the distances, obtaining monotone profiles on parity classes. We construct height-restricted threshold frontiers and maintain minima over pivot splits by weighted interval stabbing. Trapezoid transfers are unchanged.

\paragraph{Model.}
We use a word RAM with $\Theta(\log(2+n))$-bit words and word-sized parenthesis identifiers. Assume $1\leq k\leq n$: check $k=0$ by a stack, reduce $k>n$ to $n$ (deleting the string costs $n$), and handle empty strings directly. All logarithms are at least one; $\Ot$ suppresses only polylogarithmic factors in $2+k$.

\section{Preliminaries and decomposition}
For a parenthesis $x$, let $h(x)=1$ if it is opening and $h(x)=-1$ otherwise. Write
\[
H(i)=\sum_{a=0}^{i-1}h(S[a]),\qquad
D(i,j)=\ed(S[i,j)),\qquad d(i,j)=\min\{D(i,j),k+1\}.
\]
Let $c(x,y)$ be the minimum number of substitutions that turn $xy$ into a matching opening--closing pair. It equals $\ed(xy)$, since deleting both characters costs two and any cheaper edit sequence must turn them into a matching pair. In particular, if $e(x)=\ind_{h(x)=-1}$ and $o(x)=1-e(x)$, then
\begin{equation}\label{eq:cost}
e(x)+o(y)\leq c(x,y)\leq 1+o(x)+o(y).
\end{equation}

Equivalently, $D(i,j)$ is the minimum cost of a noncrossing partial matching on $[i,j)$, charging $c(S[a],S[b])$ for each pair and one per unmatched position. A matching yields substitutions and deletions. Conversely, retain pairs with two original endpoints in an edit alignment to a Dyck string; charge each unmatched original position to its deletion or its inserted partner, and each retained pair to substitutions at its endpoints.

We have $D(i,i)=0$, $D(i,i+1)=1$, and
\begin{equation}\label{eq:basic}
D(i,j)\leq D(i,m)+D(m,j),\qquad |H(j)-H(i)|\leq 2D(i,j),
\end{equation}
by concatenation and the fact that one edit changes total height by at most two.

\paragraph{Decomposition.}
We use the interface of Fried et al.~\cite[Claim 2.3, Lemmas 2.1 and 3.1--3.4, Algorithm 1]{F} (numbering in arXiv:2111.02336v2). Linear preprocessing either determines that the distance exceeds $k$ or preserves the distance while leaving at most $2k$ valleys, i.e., positions $v$ with $H(v-1)>H(v)<H(v+1)$. We use $S$, $n$ and $H$ for the resulting string, its length and its height function. Put $M=\bigcup_{v\text{ valley}}\{v-1,v,v+1\}$.

A trapezoid $T=(a,b,c,d)$ satisfies $a<b\leq c<d$, $H(b)-H(a)=b-a=d-c$, $H(a)=H(d)$, $H(b)=H(c)$, and $H(x)\geq H(b)$ for $b\leq x\leq c$. A trapezoid is maximal if there is no distinct trapezoid $(a',b',c',d')$ with $a'\leq a$, $b'\geq b$, $c'\leq c$ and $d'\geq d$. It is tall if $b-a\geq2k$. Their interfaces are
\[
I_{\rm out}(T)=[a,a+2k]\cup[d-2k,d],\quad
I_{\rm in}(T)=[b-2k,b]\cup[c,c+2k].
\]
Clusters are the connected components of the cycle on $0,\ldots,n$ after replacing each tall maximal trapezoid's two side paths by edges $(a,d)$ and $(b,c)$ and removing their internal vertices. The cluster containing $a,d$ is the trapezoid's parent, and that containing $b,c$ its child. If $\ed(S)\leq k$, these relations form an alternating rooted tree. For a cluster $C$ with child trapezoids $T_u$ and optional parent trapezoid $T$, define
\[
E=E(C)=C\cup\bigcup_u I_{\rm out}(T_u)\cup I_{\rm in}(T),\qquad P=P(C)=M\cap E,
\]
omitting the parent term at the root, which contains $0,n$. Child spans have disjoint interiors, and $E\cap[a_u,d_u]=I_{\rm out}(T_u)$. Capped distances on each child outer interface are supplied. For other $i,j\in E$ with $j-i\geq2$, whenever $D(i,j)\leq k$,
\begin{equation}\label{eq:rec}
D(i,j)=\min\begin{cases}
D(i,m)+D(m,j)&m\in Q_{i,j},\\
c(S[i],S[j-1])+D(i+1,j-1)&i+1,j-1\in E,
\end{cases}
\end{equation}
where $Q_{i,j}=E\cap(i,j)\cap(P\cup\{i+1,i+2,j-2,j-1\})$. The minimum ranges over permitted transitions (empty minimum $+\infty$). Each transition upper-bounds $D$ even above threshold; thus capping the recurrence is always valid.

The tree is constructed in $O(n)$ time. If $\ed(S)\leq k$, there are at most $2|V|+2$ maximal trapezoids for valley set $V$, at most $4k$ characters outside their sides, and fewer than $4k$ side characters per non-tall trapezoid. Each interface contributes $O(k)$ endpoints and $O(1)$ pivot copies. Counting these copies gives
\begin{equation}\label{eq:bounds}
\sum_C |E(C)|=O(k^2),\quad \sum_C |P(C)|=O(k),\quad \#\{\text{tall trapezoids}\}=O(k).
\end{equation}
To ensure these bounds on all inputs, first verify that the graph of clusters and tall trapezoids is a rooted tree with $0,n$ in its root cluster. Reject also if the number of maximal trapezoids exceeds $2|V|+2$ or the number of characters outside all their sides exceeds $4k$. These tests take linear time, use the necessary conditions in~\cite[Lemmas 3.1--3.2]{F}, and guarantee~\eqref{eq:bounds} before any interface expansion. Sorting and indexing the lists takes $O(k^2\log(2+k))$ time. The trapezoid transfer algorithm of Fried et al. computes all capped entries on $I_{\rm out}(T)$ from those on $I_{\rm in}(T)$ (all pairs $i\leq j$ in the interface) in $O(k^2)$ time and space after linear deterministic longest-common-extension preprocessing.

\section{Height-normalized frontiers}
\begin{lemma}[Endpoint monotonicity]\label{lem:mono}
For $i+2\leq j$,
\begin{equation}\label{eq:mono}
D(i+2,j)-D(i,j)\leq \frac{H(i+2)-H(i)}2.
\end{equation}
Consequently the quantities
\[
L(i,j)=2D(i,j)+H(j)-H(i),\qquad
R(i,j)=2D(i,j)+H(i)-H(j)
\]
are nondecreasing as $i$ decreases by steps of two and as $j$ increases by steps of two, respectively. Both are nonnegative, and if $D(i,j)\leq k$ then both are at most $4k$.
\end{lemma}
\begin{attachedproof}
Remove $x=S[i]$ and $y=S[i+1]$ from an optimal matching. We show that the cost increases by at most $1-e(x)-e(y)$. If neither is matched, the cost decreases by two. If they are matched together, or exactly one has a later partner (which is left unmatched), the decrease is the removed pair cost, at least $e(x)+e(y)-1$ by~\eqref{eq:cost}.

Otherwise, both have later partners $u,v$ in that order. Noncrossing forces the pairs $(y,u)$ and $(x,v)$. Replace the two pairs by $(u,v)$. An arc with exactly one endpoint strictly between $u$ and $v$ would cross $(y,u)$ or $(x,v)$, so the new matching is noncrossing. The cost increase is at most
\[
c(u,v)-c(y,u)-c(x,v)\leq 1-e(x)-e(y)
\]
by~\eqref{eq:cost}. This proves~\eqref{eq:mono}. Reversing the string and exchanging opening and closing parentheses gives the corresponding right-end inequality. Rearranging these inequalities proves monotonicity; nonnegativity and the bound $4k$ follow from~\eqref{eq:basic}.
\end{attachedproof}

\begin{lemma}[Zero normalized suffix]\label{lem:zero}
If $z=j-2$ and $2c(S[z],S[z+1])+H(z)-H(j)=0$, then $R(i,z)=R(i,j)$ for every $i\leq z$.
\end{lemma}
\begin{attachedproof}
Concatenation in~\eqref{eq:basic} gives $R(i,j)\leq R(i,z)$ under the hypothesis, and Lemma~\ref{lem:mono} gives the reverse inequality.
\end{attachedproof}

\paragraph{Height eligibility.}
Fix a cluster with $N=|E|$ and $r=|P|$. For $i\in E$, parity $p\in\{0,1\}$ and integer $0\leq t\leq4k$, define
\begin{align*}
J_{i,p,t}&=\{j\in E:j\geq i,\ j\equiv p\pmod 2,\ H(j)\leq H(i)+2k-t\},\\
F_{i,p}(t)&=\min\{j\in J_{i,p,t}: R(i,j)>t\}.
\end{align*}
An empty minimum is $+\infty$. Lemma~\ref{lem:mono} gives, for $j\in J_{i,p,t}$,
\begin{equation}\label{eq:frontier}
R(i,j)\leq t\quad\Longleftrightarrow\quad j<F_{i,p}(t).
\end{equation}
Eligibility ensures that the equivalent distance threshold $\floor{(t-H(i)+H(j))/2}$ is at most $k$. The monotonicity used here concerns the uncapped normalized distances, not $d(i,j)$. Parity refers to string indices, not ranks in $E$.

\begin{lemma}[Distance queries]\label{lem:access}
The $2(4k+1)$ frontiers of a row support a test $D(i,j)\leq v$ for $0\leq v\leq k$ in constant time, and retrieval of $d(i,j)$ in $O(\log(2+k))$ time.
\end{lemma}
\begin{attachedproof}
Reject if $|H(i)-H(j)|>2k$ or $t=2v+H(i)-H(j)<0$. Otherwise $t\in[0,4k]$ and $j$ is eligible, so apply~\eqref{eq:frontier}. Binary search for the smallest successful $v$ (or return $k+1$). The test also works for a partial row when the queried threshold is settled at $j$.
\end{attachedproof}

\section{Dynamic split minima}\label{sec:split}
We maintain the split cost $G(i,j)=\min_{m\in P\cap(i,j)}(D(i,m)+D(m,j))$ while processing rows in decreasing order of their left endpoints and processing blocks within each row from left to right.

\subsection{Safe monotone completion}
Partition $E$ by height bucket $b(x)=\floor{H(x)/k}$ and parity. A pivot $m$ needs only left and right classes with bucket index within two of $b(m)$, by~\eqref{eq:basic}. In a permitted class, $|H(x)-H(m)|\leq3k-1$.

For a fixed pivot and a permitted pair of left and right classes, traverse $i<m$ in decreasing order and $j>m$ in increasing order, respectively. Define the prefix maxima
\begin{align*}
A_m(i)&=\max\bigl(0,\ \max_{x\geq i,\ x<m}(2d(x,m)+H(m)-H(x))\bigr),\\
B_m(j)&=\max\bigl(0,\ \max_{m<y\leq j}(2d(m,y)+H(m)-H(y))\bigr),
\end{align*}
where each maximum ranges over its class. Both profiles are monotone in traversal order and take integer values in $[0,5k+2]$, since $d\leq k+1$ and the height difference is at most $3k-1$. Each therefore has $O(k)$ constant pieces.

\begin{lemma}[Safe completion]\label{lem:complete}
The surrogate distances
\[
\widehat D(i,m)=\frac{A_m(i)-H(m)+H(i)}2,\qquad
\widehat D(m,j)=\frac{B_m(j)-H(m)+H(j)}2
\]
equal the true distances up to $k$, and are at least $k+1$ otherwise.
\end{lemma}
\begin{attachedproof}
Each capped normalized value is at most its exact value. Exact values are nonnegative and nondecreasing along the class by Lemma~\ref{lem:mono}; thus their capped prefix maximum never exceeds the current exact value. At distance at most $k$, the current capped value is exact, forcing equality. Otherwise the maximum is at least the current capped normalized value, reconstructing a distance of at least $k+1$.
\end{attachedproof}
Consequently a split comparison at threshold at most $k$ reduces to minimizing
\begin{equation}\label{eq:split}
2(\widehat D(i,m)+\widehat D(m,j))=H(i)+H(j)+A_m(i)+B_m(j)-2H(m)
\end{equation}
over retained pivots $i<m<j$. The surrogates are nonnegative, so any operand above $k$ (with surrogate at least $k+1$) prevents a split from passing a threshold test at most $k$.

\subsection{Maintaining the intervals}
For each permitted pair of left and right classes, maintain a weighted interval stabbing structure on the sorted endpoint list of the right class. Store intervals at their canonical segment-tree nodes in balanced multisets with cached minima and unique identifiers. Insertion and deletion cost $O(\log^2(2+N))$, point queries $O(\log(2+N))$. Only class pairs admitting a pivot are created; each pivot participates in at most $100$ pairs (five buckets and two parities per side). A deterministic sorted dictionary indexes the class pairs; precomputed ranks in the right lists permit point queries in $O(\log(2+N))$ time, including dictionary lookup.

Sweep rows in decreasing order. Within a row process singleton pivots and intervening blocks from left to right (Section~\ref{sec:construct}). After completing row $m$, build $B_m$ by scanning the right lists. In row $i<m$, finish column $m$ before updating its permitted left-class offset:
\[
A_m\gets\max(A_m,0,2d(i,m)+H(m)-H(i)).
\]
On first activation or a change, replace the pivot's intervals by the $B_m$ pieces with weights $A_m+B_m(j)-2H(m)$, supported on $j>m$. Do not activate for $i\geq m$ or nonpermitted classes.

\Needspace{6\baselineskip}\begin{lemma}[Sweep invariant]\label{lem:sweep}
At a query in a current block, the structure correctly tests $G(i,j)$ at any threshold at most $k$, provided preceding blocks are complete. Preparation and updates cost
\[
O\bigl(Nr\log(2+k)+rk^2\log^2(2+N)\bigr).
\]
\end{lemma}
\begin{attachedproof}
Every eligible pivot $i<m<j$ has a completed right profile, and its singleton column has been processed in the current row. Thus its offset equals the defining prefix maximum. Pivots $m\geq j$ have support strictly right of $j$, and $m\leq i$ have never been activated. In particular, the pivot at a singleton column cannot contribute to the split minimum at that column. The query minimum plus $H(i)+H(j)$ is precisely~\eqref{eq:split} minimized over retained pivots. Lemma~\ref{lem:complete} proves correctness, also for queries to earlier columns of the current non-pivot block.

Scanning the right profiles and retrieving singleton distances cost $O(Nr\log(2+k))$ by Lemma~\ref{lem:access}. Each $A_m$ changes $O(k)$ times per class, including activation; each change replaces $O(k)$ intervals in constantly many structures. There are $O(rk^2)$ interval updates in total.
\end{attachedproof}

\section{Constructing the frontiers}\label{sec:construct}
Fix row $i$, with larger rows complete. Partition $E\cap[i,n]$ into singleton pivots and intervening blocks ($\leq2r+1$). Process them left to right. Initially every frontier is $+\infty$; finite frontiers record first eligible failures, and infinite ones certify all eligible endpoints in completed blocks.

\subsection{Threshold decision oracle}
To test $R(i,j)\leq t$ at an eligible endpoint $j\in J_{i,p,t}$ in the current block, set $v=\floor{(t-H(i)+H(j))/2}$. Reject if $v<0$; for $j-i\leq2$ use direct distances. For child-interface cells, use the supplied capped table, identified by binary search among the disjoint child spans. Otherwise test the permitted transitions of~\eqref{eq:rec}:
\begin{itemize}
\item Splits at $i+1,i+2$ and endpoint pairing use a known short cost and a completed row (Lemma~\ref{lem:access}). Negative remaining thresholds fail.
\item Pivot splits use Lemma~\ref{lem:sweep}.
\item For $m=j-1$ or $j-2$, put $w=2D(m,j)+H(m)-H(j)\geq0$. The split succeeds exactly when $R(i,m)\leq t-w$. If $w>0$, reject when $t-w<0$ and otherwise read the frontier at the strictly smaller threshold. Its distance threshold is $v-D(m,j)\leq k$, so $m$ is eligible. The query lies in an earlier block or at a settled threshold in the current block. If the remaining distance threshold is negative, reject this transition directly.
\end{itemize}

\paragraph{Zero-cost suffixes.}
The remaining case $w=0$ requires a suffix of length two (a singleton has normalized cost one or three). Precompute links $x\to x-2$ whenever both endpoints belong to $E$ and $2D(x-2,x)+H(x-2)-H(x)=0$. These links form chains; their smallest endpoints are computable in $O(N\log(2+N))$ time.

For a query at $j$, let $z$ be the earliest chain endpoint at least $i$: the maximum of the chain minimum and the first integer at least $i$ of parity $j$. Lemma~\ref{lem:zero} gives $R(i,j)=R(i,z)$. Heights are nondecreasing along the chain toward $j$, hence $z$ is eligible. If $z$ is in an earlier block, read its settled frontier at threshold $t$. Otherwise, evaluate the remaining oracle tests at $z$. By the choice of $z$, no proper zero-cost suffix split is possible there; a split at $i$ is excluded, and short cells are base cases. A missing link due to an absent endpoint corresponds to a forbidden split in~\eqref{eq:rec}.

Thus the oracle requires only earlier blocks or strictly smaller thresholds, with zero-cost dependencies removed by equality. Its time is $O(\log(2+N+k))$, including endpoint lookups. All tests are at distance thresholds at most $k$, so the capped recurrence is valid even when $D(i,j)>k$.

\subsection{Processing a block}
Maintain, for each parity, an ordered set of thresholds whose frontiers remain infinite, supporting successor queries and deletions in $O(\log(2+k))$ time. Process unresolved thresholds in increasing order, merging the parity orders. For the next threshold $t$ of parity $p$, find the last eligible endpoint in the block:
\begin{enumerate}
\item If none exists, stop processing this parity in the block: higher thresholds have smaller eligible sets.
\item If that endpoint satisfies the threshold, so do all eligible endpoints by monotonicity. Higher thresholds also hold on their smaller eligible sets. Stop processing this parity in the block.
\item Otherwise find the first eligible failure by binary search, set $F_{i,p}(t)$ to its position, delete $t$ from the unresolved set, and continue.
\end{enumerate}
Finite frontiers determine the predicate at every eligible endpoint; infinite ones certify it in settled blocks. Merging parity orders ensures that every strictly smaller threshold is settled in both parities before an oracle call, including one-character suffix dependencies. After a singleton $m>i$, update the pivot as in Section~\ref{sec:split}.

\paragraph{Height-restricted search.}
Eligible endpoints may have gaps. For each parity, store a segment tree on the sorted list of endpoints of that parity, with the minimum height at each node. Find the last eligible endpoint in any range in $O(\log(2+N))$ time by examining canonical nodes right to left and descending in the first qualifying node. A prefix of the block contains a failure precisely if its last eligible endpoint exists and fails the oracle. This prefix predicate is monotone, so binary search locates the first eligible failure in $O(\log(2+N)\log(2+N+k))$ time.

\begin{lemma}[Cluster algorithm]\label{lem:cluster}
Given child-interface tables, a cluster with $N$ endpoints and $r$ pivots can be processed in time
\[
O\bigl((N(k+r+1)+rk^2)\log^2(2+N+k)\bigr).
\]
All capped distances are represented by row frontiers supporting Lemma~\ref{lem:access}.
\end{lemma}
\begin{attachedproof}
Induct on decreasing rows, increasing blocks, then increasing thresholds. Earlier-row frontiers, settled current-row tests, child-interface entries and Lemmas~\ref{lem:sweep} and~\ref{lem:zero} justify each oracle call. The stopping rules and prefix search preserve the invariant: each finite frontier is the first eligible failure, and an infinite frontier passes at settled eligible endpoints. Singleton updates preserve the split invariant. Hence all completed rows represent the exact capped distances.

Each threshold causes at most one failure search per row ($O(k)$ total), and each block has at most one stopping event per parity ($O(r+1)$ total). Initialization costs $O(k)$ per row; each event costs $O(\log^2(2+N+k))$. Add the preparation and update costs of Lemma~\ref{lem:sweep}.
\end{attachedproof}

\section{Global running time}
\begin{proof}[Proof of Theorem~\ref{thm:main}]
After linear preprocessing, traverse the decomposition tree in postorder. Process each trapezoid by the published $O(k^2)$ transfer and each cluster by Lemma~\ref{lem:cluster}. For a non-root cluster materialize only its parent interface, with $O(k^2)$ entries recovered in $O(\log(2+k))$ time each. At the root return $d(0,n)$.

With $N_C=|E(C)|$ and $r_C=|P(C)|$, the cluster time is
\[
O\left(\left((k+1)\sum_C N_C+\sum_C N_Cr_C+k^2\sum_C r_C\right)\log^2(2+k)\right).
\]
By~\eqref{eq:bounds}, this is $O(k^3\log^2(2+k))$, using $\sum_C N_Cr_C\leq(\max_C r_C)\sum_C N_C$. Transfers and interface materialization contribute $O(k^3\log(2+k))$; endpoint sorting costs $O(k^2\log(2+k))$. All string preprocessing is linear.

\Needspace{3\baselineskip}Frontiers and explicit interfaces occupy $O(k^3)$ words. For each cluster, the interval structures have $O(rk\log(2+N))$ multiset records (only $O(rk)$ intervals active), and their coordinate trees use $O(Nr)$ words. Summation using~\eqref{eq:bounds}, plus linear preprocessing space, gives $O(n+k^3)$ space. All operations are deterministic comparisons, word arithmetic and standard search operations; the algorithm is combinatorial.
\end{proof}

\Needspace{7\baselineskip}\begin{corollary}[Valley-sensitive bound]\label{cor:valleys}
With $v$ valleys after preprocessing, the algorithm runs in $O(n+k^2(v+1)\log^2(2+k))$ time.
\end{corollary}
\begin{attachedproof}
The counting argument of~\cite[Lemma 3.1]{F} gives $O(v+1)$ trapezoids, $O(k(v+1))$ non-tall side characters and at most $4k$ characters outside sides. Including $O(k)$ endpoints and $O(1)$ pivot copies per interface gives $\sum_C N_C=O(k(v+1))$ and $\sum_C r_C=O(v+1)$. Substitute these bounds and $v\leq2k$ into the proof above, with the corresponding size checks on no-instances.
\end{attachedproof}

\paragraph{Conditional optimality.}
Setting $k=n$ solves unrestricted Dyck edit distance, since deleting the entire string costs $n$. Chang~\cite[Corollary 1]{Chang} reduces $3t$-Clique on an $m$-vertex graph to Dyck edit distance on a string of length $O(m^{t+1}\log m)$ over ten symbols. For any fixed $0<\varepsilon<2$, a combinatorial $O(n+k^{3-\varepsilon})$-time algorithm would therefore solve $3t$-Clique in $m^{(3-\varepsilon)(t+1)+o(1)}$ time. For sufficiently large fixed $t$, $(3-\varepsilon)(t+1)\leq (1-\varepsilon/6)3t$. This contradicts the combinatorial clique conjecture that, for every fixed $\eta>0$, no combinatorial algorithm solves $q$-Clique in $O(m^{(1-\eta)q})$ time for all sufficiently large fixed $q$. The restriction to multiples of three is immaterial by adding at most two universal vertices. Thus the cubic parameter exponent is conditionally optimal in the combinatorial model.


\begin{thebibliography}{9}
\raggedright
\setlength{\itemsep}{1pt}
\bibitem{BO} Arturs Backurs and Krzysztof Onak. Fast Algorithms for Parsing Sequences of Parentheses with Few Errors. In \textup{Proceedings of the 35th ACM SIGMOD-SIGACT-SIGAI Symposium on Principles of Database Systems (PODS)}, pages 477--488, 2016.
\bibitem{F} Dvir Fried, Shay Golan, Tomasz Kociumaka, Tsvi Kopelowitz, Ely Porat, and Tatiana Starikovskaya. An Improved Algorithm for The $k$-Dyck Edit Distance Problem. \textup{ACM Transactions on Algorithms}, 20(3), Article 26, 2024. \href{https://doi.org/10.1145/3627539}{doi:10.1145/3627539}; \href{https://arxiv.org/abs/2111.02336v2}{arXiv:2111.02336v2} (lemma numbering used here).
\bibitem{Durr} Anita D\"urr. Improved Bounds for Rectangular Monotone Min-Plus Product and Applications. \textup{Information Processing Letters}, 181:106358, 2023. \href{https://doi.org/10.1016/j.ipl.2023.106358}{doi:10.1016/j.ipl.2023.106358}; corrected full version \href{https://arxiv.org/abs/2208.02862v4}{arXiv:2208.02862v4}, 2026.
\bibitem{Jin} Ce Jin, Jaewoo Park, Barna Saha, and Yinzhan Xu. Deterministic Monotone Min-Plus Product and Convolution. In \textup{53rd International Colloquium on Automata, Languages, and Programming (ICALP)}, LIPIcs 374, pages 119:1--119:23, 2026. \href{https://doi.org/10.4230/LIPIcs.ICALP.2026.119}{doi:10.4230/LIPIcs.ICALP.2026.119}; \href{https://arxiv.org/abs/2605.07150v2}{arXiv:2605.07150v2}.
\bibitem{Uznanski} Przemys\l{}aw Uzna\'nski. Rectangular Matrix Multiplication from Polynomial Products. \href{https://arxiv.org/abs/2610.10494v2}{arXiv:2610.10494v2}, October 2026.
\bibitem{Das} Debarati Das, Jacob Gilbert, MohammadTaghi Hajiaghayi, Tomasz Kociumaka, and Barna Saha. Weighted Edit Distance Computation: Strings, Trees, and Dyck. In \textup{Proceedings of the 55th Annual ACM Symposium on Theory of Computing (STOC)}, pages 377--390, 2023. \href{https://doi.org/10.1145/3564246.3585178}{doi:10.1145/3564246.3585178}.
\bibitem{Chang} Yi-Jun Chang. Hardness of RNA Folding Problem with Four Symbols. In \textup{27th Annual Symposium on Combinatorial Pattern Matching (CPM)}, LIPIcs 54, pages 13:1--13:12, 2016. Full version \href{https://arxiv.org/abs/1511.04731v3}{arXiv:1511.04731v3}, 2018.
\end{thebibliography}
\end{document}